\documentclass[sigconf,nonacm]{acmart}

\usepackage{booktabs}
\usepackage{pgfplots}
\pgfplotsset{compat=1.17}
\setcopyright{none}
\renewcommand\footnotetextcopyrightpermission[1]{}

\newcommand{\W}{W}
\begin{document}

\title{Beyond the Kernel: An Empirical Study of Sliding-Window Attention Defects in LLM Inference Engines}

\author{Adarsh Dubey}
\affiliation{%
  \institution{Independent Researcher}
  \country{India}}
\email{adarshiist@gmail.com}

\begin{abstract}
Sliding-window attention and attention sinks have become standard in open-weight language models,
and every major inference engine has had to retrofit them into its kernels, key--value caches and
speculative decoding paths. We report what is, to our knowledge, the first empirical study of the defects this has produced.
From 3,171 GitHub issues and pull requests across seven inference stacks (vLLM, SGLang, Hugging Face
Transformers, FlashInfer, FlashAttention, TensorRT-LLM and llama.cpp) we identify 636 verified
defects; an author-labelled sample puts the precision of this set at 98\%, and our estimates suggest
it is a lower bound. Only 9\% of the defects live in attention kernels. Most are in key--value
cache management (45\%) and in the glue code that connects backends to the rest of the engine
(27\%). About two in five (39\%) are silent, meaning the engine keeps running and produces plausible
but wrong output, and silence is far from evenly spread. Window convention errors are silent 77\% of
the time and attention-sink errors 74\%, compared with 20\% for cache-management defects, which
usually crash. A source-level audit of five stacks shows why the
convention class exists at all: the same configuration value means $\W$ keys in one library and
$\W{-}1$ keys back in another, so each engine converts it by hand. We use a differential test to
confirm one such defect in SGLang, where the Triton backend attends one key fewer during decoding
than during prefill. Two earlier fixes for it had been abandoned, because its effect
falls below numerical noise for the large windows of today's popular models; we find evidence that it is
measurable for gpt-oss and contribute a verified fix upstream.
\end{abstract}

\maketitle

\section{Introduction}

A transformer with sliding-window attention restricts each token to the most recent $\W$ keys
instead of the whole sequence. The idea dates back to Longformer~\cite{beltagy2020longformer}, but it
moved into the mainstream only recently. Mistral~7B uses a window of 4,096 tokens on every
layer~\cite{jiang2023mistral}; Gemma~2 alternates local and global layers~\cite{gemma2}, and Gemma~3
uses five local layers for each global one~\cite{gemma3}; gpt-oss combines 128-token windows with
learned attention sinks~\cite{gptoss}. For an inference engine this is not a single feature. The
window has to be honoured by every attention kernel, by the code that decides which keys a request
may still need, by the memory manager that frees keys once they fall out of the window, and by
speculative decoding, which runs a second model alongside the first.

The attention kernel is the part of this stack that has received the most attention from
researchers. FlashAttention and its successors~\cite{dao2022flashattention,dao2023flashattention2,shah2024flashattention3},
FlexAttention~\cite{dong2024flex} and FlashMask~\cite{wang2025flashmask} all support sliding windows,
and their masking logic is carefully tested. We wanted to know whether that is where sliding-window
defects actually occur, how they show themselves, and which of them escape notice.

To find out, we collected 3,171 issues and pull requests that mention sliding windows or attention
sinks in seven inference stacks, filtered them in two stages, and arrived at 636 verified defects.
We classified each by root cause, symptom and the layer of the code it lives in, and validated the
labels against a sample the author labelled by hand. We also read the window-handling code of five
stacks at fixed commits, and built a differential testing harness that compares each engine
backend against a reference implementation token by token.

This paper makes four contributions:
\begin{itemize}
  \item A dataset of 636 sliding-window and attention-sink defects, with a codebook and labels
        validated against an author-labelled sample (Section~\ref{sec:method}).
  \item An analysis of where these defects live, what goes wrong and which defects are silent
        (Section~\ref{sec:results}). Kernels account for only 9\%; silent defects cluster in the
        semantic classes that crash-oriented testing cannot see.
  \item A source-level audit of window conventions across five stacks, which explains why
        off-by-one errors keep appearing (Section~\ref{sec:audit}).
  \item A differential testing harness that confirmed a silent defect in SGLang, together with an
        analysis of why it survived and a verified fix contributed upstream
        (Section~\ref{sec:case}).
\end{itemize}

\section{Background}
\label{sec:background}

\paragraph{Windows and conventions.}
In a causal sliding window of size $\W$, the query at position $i$ attends to keys in a range that
ends at $i$. Hugging Face Transformers, which most model releases treat as the reference,
defines that range as $(i-\W, i]$, so a window of $\W$ covers exactly $\W$ keys including the query.
FlashAttention~\cite{dao2023flashattention2} and FlashInfer parametrise the window differently: they
take a left extent $L$ and attend to $[i-L, i]$, which is $L+1$ keys. To reproduce a model's window,
a caller must pass $L = \W - 1$. Nothing is wrong with either choice, but the two coexist inside
every engine that supports more than one backend.

\paragraph{Alignment.}
When a request already has keys in its cache, the new queries do not start at position zero. Kernels
therefore align queries to the end of the key sequence: a query's absolute position is its index in
the batch plus the number of keys minus the number of queries. Prefill with a cached prefix,
chunked prefill and decoding each compute this offset in slightly different code.

\paragraph{Sinks.}
StreamingLLM~\cite{xiao2024streamingllm} observed that a large share of attention goes to the first
few tokens and proposed keeping those tokens alongside the window. gpt-oss~\cite{gptoss} instead
learns a per-head sink logit that is added to the softmax denominator. Both are called attention
sinks; they are different mechanisms and interact with the window differently.

\paragraph{Caches.}
Keys that fall out of every query's window can be freed. Engines that serve hybrid models keep
separate pools for local and global layers and must reconcile them when a request is preempted,
offloaded or matched against a cached prefix~\cite{vllmhybrid,kwon2023vllm,zheng2024sglang}.

\section{Methodology}
\label{sec:method}

\subsection{Collection}
We used the GitHub search API to query seven repositories: vLLM, SGLang, Hugging Face Transformers,
FlashInfer, FlashAttention, TensorRT-LLM and llama.cpp. A first attempt that searched issue bodies
for terms such as \emph{sliding window} hit the API's limit of 1,000 results per query and was
dominated by bug reports that merely pasted a model configuration. We therefore searched titles
for nine window and sink terms in each repository, and searched bodies only within issues labelled
as bugs. This produced 3,171 unique issues and pull requests.

\subsection{Screening and labelling}
We kept items whose title names windows or sinks and that carry a bug label or a defect word in
the title, which left 831 candidates. Each candidate was then labelled twice, independently, using
a codebook (Table~\ref{tab:codebook}) and LLM assistance. The two passes agreed well
(Cohen's~$\kappa$~\cite{cohen1960kappa} 0.85 on relevance and 0.87--0.94 on the other fields),
but when we read the items they agreed on, we found that both were lenient in the same way. Both
accepted refactors and performance work on correct code as defects. A FlashInfer pull request that
tightened a loop bound for windowed prefill, a pure speed-up with unchanged output, was marked
relevant by both, and so were 75 other items that the strict stage later rejected. High agreement does not help when
both raters share a bias, so we used this stage only as a screen. The 730 items that either pass
marked relevant went through a second, strict verification that accepts an item only if its text
describes behaviour that was wrong and attributes it to window or sink handling. This produced 636
verified defects.

\begin{table}[t]
\caption{Codebook used to label each defect.}
\label{tab:codebook}
\small
\begin{tabular}{@{}lp{6.0cm}@{}}
\toprule
\textbf{Root cause} & \\
\midrule
CONV  & window convention: off-by-one, inclusive vs.\ exclusive bound, $\W$ vs.\ $\W{-}1$ \\
ALIGN & query/key position alignment (prefixes, chunking, decoding) \\
CACHE & KV-cache management for windowed layers \\
SINK  & attention-sink handling (learned logits or kept tokens) \\
LAYER & which layers are windowed; window value plumbing \\
SPEC  & speculative decoding with windows \\
UNSUP & window silently ignored or unsupported combination not rejected \\
OTHER & everything else \\
\midrule
\textbf{Symptom} & SILENT, CRASH, MEM, PERF, UNCLEAR \\
\textbf{Layer} & kernel, backend glue, model code, cache manager, configuration \\
\bottomrule
\end{tabular}
\end{table}

\subsection{Validation and recall}
The author labelled a stratified random sample of 60 items by hand: 50 that the strict stage
accepted and 10 that it rejected. Agreement on whether an item is a defect was 91.7\%
($\kappa = 0.66$). Of the 50 accepted items, the author agreed that 49 were defects, a precision of
98\% (95\% Wilson interval~\cite{wilson1927} 90--100\%). The strict stage is conservative: the author
judged 4 of the 10 rejected items to be defects, which suggests roughly 38 further defects (16--65)
among the 94 rejections. On the 49 items both labelled as defects, root cause agreed 91.8\%
($\kappa = 0.87$) and symptom 93.9\% ($\kappa = 0.92$).

To estimate what the title-based collection misses, we labelled two random samples of 60: one
from the 956 window-titled items the screen excluded, and one from the 1,384 items that matched
only in their body. They contained 2 and 5 defects respectively, which extrapolates to about 147
missed defects (59--359) and a pipeline recall of about 81\% (64--92\%). All counts in this paper
should therefore be read as lower bounds.

\section{Results}
\label{sec:results}

\subsection{Where do the defects live?}

Table~\ref{tab:layer} breaks the defects down by the part of the code that had to change.
Attention kernels, the part of the stack most often studied and verified, account for only 57 of
636 defects. Most defects are in the key--value cache manager, which decides what to keep, free,
offload and reuse, and in the glue code that translates an engine's metadata into the arguments a
kernel expects.

\begin{table}[t]
\caption{Defects by the layer of code that was changed.}
\label{tab:layer}
\small
\begin{tabular}{@{}lrrr@{}}
\toprule
Layer & Defects & Share & Silent \\
\midrule
KV-cache manager   & 285 & 44.8\% & 53 (19\%) \\
Backend glue       & 170 & 26.7\% & 90 (53\%) \\
Model code         & 83  & 13.1\% & 53 (64\%) \\
Attention kernel   & 57  & 9.0\%  & 45 (79\%) \\
Configuration/CLI  & 41  & 6.4\%  & 7 (17\%) \\
\midrule
Total              & 636 &        & 248 (39\%) \\
\bottomrule
\end{tabular}
\end{table}

The silent column already hints at a pattern. Kernel defects are rare, but four in five of them are
silent: a kernel that computes the wrong function rarely crashes. Cache-manager defects are common
and mostly loud, because a wrong index or a premature free tends to end in an exception or an
out-of-memory error.

\subsection{What goes wrong?}

Key--value cache management is the most common root cause, at 275 defects (43.2\%, 95\% CI
39.4--47.1\%). It is followed by layer selection and window plumbing (73, 11.5\%), speculative
decoding (61, 9.6\%), unsupported combinations that are silently accepted (59, 9.3\%), sink handling
(50, 7.9\%), other causes (49, 7.7\%), alignment (35, 5.5\%) and window conventions (34, 5.3\%).
Across all defects, 39.0\% are silent, 31.6\% crash, 11.3\% affect memory, 9.3\% affect only
performance, and 8.8\% cannot be classified from the text.

\subsection{Which defects are silent?}

\begin{figure}[t]
\centering
\begin{tikzpicture}
\begin{axis}[
  xbar, width=0.95\linewidth, height=5.4cm,
  xmin=0, xmax=100, xlabel={Silent share (\%)},
  symbolic y coords={CACHE,SPEC,LAYER,OTHER,UNSUP,ALIGN,SINK,CONV},
  ytick=data, bar width=7pt, enlarge y limits=0.08,
  nodes near coords, nodes near coords style={font=\scriptsize},
  every node near coord/.append style={xshift=2pt},
  tick label style={font=\small}, label style={font=\small}]
\addplot[fill=black!35, draw=black!60] coordinates {
  (20.4,CACHE) (32.8,SPEC) (32.9,LAYER) (53.1,OTHER)
  (61.0,UNSUP) (65.7,ALIGN) (74.0,SINK) (76.5,CONV)};
\end{axis}
\end{tikzpicture}
\caption{Share of silent defects within each root cause. The semantic classes at the top are
uncommon but mostly silent; the common cache-management class mostly crashes.}
\label{fig:silent}
\end{figure}
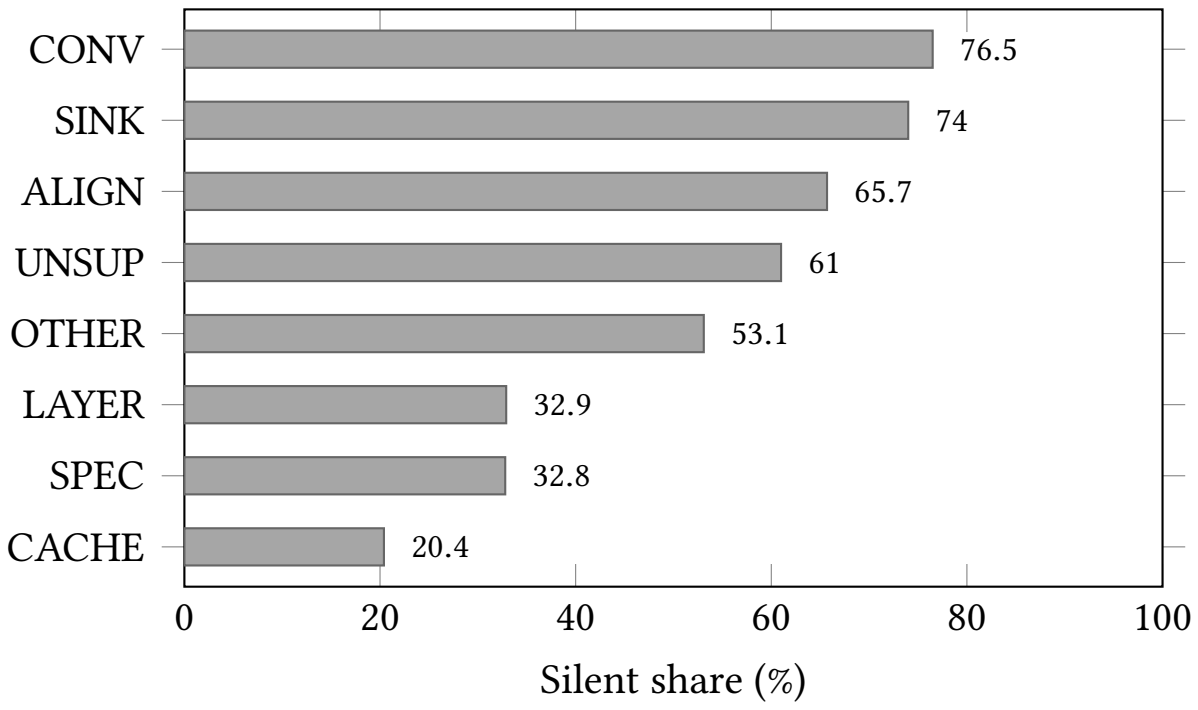

Figure~\ref{fig:silent} shows the share of silent defects within each root cause. The ordering is
almost the reverse of the frequency ordering above. Window-convention defects are the second-least
common cause but the most often silent (26 of 34, 76.5\%); sink defects follow at 74.0\%, alignment
at 65.7\% and unsupported combinations at 61.0\%. Cache-management defects, the most common cause,
are silent only 20.4\% of the time.

We consider this the most important result of the study. The defects that testing finds easily are
the ones that crash, and those are mostly cache-management defects. The defects that testing does not find
are semantic: the engine computes a slightly different function from the one the model defines.
No exception is raised, the output still reads well, and an end-to-end accuracy benchmark on a
production model may not move at all.

\subsection{Recurrence and time}

Eighty defects (12.6\%) are explicitly regressions or second fixes of an earlier problem. Of the 476
defects that are closed, the median was open for three days (75th percentile 21, 90th percentile
65). The study is dominated by recent activity: 541 of the 636 defects were reported in 2026, against
67 in 2025, 25 in 2024 and 3 in 2023, which tracks the spread of hybrid local/global models through
the engines. By repository, SGLang accounts for 277 defects, vLLM for 219, Transformers for 63,
llama.cpp for 26, TensorRT-LLM for 25, FlashInfer for 21 and FlashAttention for 5. These counts
reflect each project's habits as much as its code: SGLang and vLLM tend to file many small fix
pull requests, which makes their defects easy to find.

\section{Auditing window conventions}
\label{sec:audit}

The frequency of convention defects made us ask how the five stacks actually interpret a window.
We read the relevant source at fixed commits (FlashAttention 928cdea, FlashInfer 7a651a1, vLLM 77e128b,
SGLang 2732383 and Transformers f49b28c) and traced the configured window $\W$ from the model
configuration to the comparison inside each kernel.

\begin{table}[t]
\caption{What a configured window of $\W$ becomes in each component.}
\label{tab:audit}
\small
\begin{tabular}{@{}p{3.5cm}p{4.2cm}@{}}
\toprule
Component & Keys attended \\
\midrule
Transformers (causal mask) & $\W$, including the query (reference) \\
FlashAttention 2/3, FlashInfer & $L+1$ for a left extent $L$; callers must pass $\W{-}1$ \\
vLLM, all main backends & $\W$ \\
SGLang FlashInfer, FA3, torch & $\W$ \\
SGLang Triton (decode) & $\W{-}1$ (defect, Section~\ref{sec:case}) \\
SGLang aiter unified attention & $\W{-}1$ by arithmetic (unverified) \\
Transformers (bidirectional) & $\W$ per side; consistent with the flash path only through a $+1$ workaround in Gemma~3 \\
\bottomrule
\end{tabular}
\end{table}

Table~\ref{tab:audit} summarises what we found. vLLM converts the window consistently in every
main backend. SGLang converts it correctly in most of its backends and incorrectly in two, and the
two errors are versions of the same mistake: a value that has already been converted is treated as
if it had not been, so each backend ends up one key short. Transformers itself uses two meanings for the same integer, $\W$ keys for causal
masks and $\W$ keys per side for bidirectional ones, and Gemma~3 adds one to its window to make its
FlashAttention path agree with its other paths. A defect in FlashInfer's split-KV planner that the
code suggested for non-causal windows did not reproduce: 64 configurations matched an FP32
reference within bfloat16 noise. We report it as a negative result.

\section{Case study: a defect below the noise floor}
\label{sec:case}

\subsection{Differential testing}
Our harness asks each backend of an engine to generate greedily from prompts longer than the
window, recording the log-probability of every generated token. Transformers then re-scores the
same token sequence in a single FP32 pass. A correct backend differs from the reference by
numerical noise at every position. A backend that attends the wrong set of keys differs more, and
only at positions where the window matters. Small random-weight models with a window of 16 make a
single missing key easy to see: one key out of sixteen is a large change.

\subsection{The defect}
SGLang's Triton backend computes the right window during prefill but keeps one key too few during
decoding. Its models pass the window as a left extent ($\W - 1$); the FlashInfer backend converts it
back to a key count by adding one, while the Triton decode path takes the minimum of the sequence
length and the left extent, and the sequence length already includes the current token. Our first
check compared Triton against a reference whose window was one key shorter. Its decode error fell
from 0.049 to 0.011, closer but still well above the noise floor. The shorter reference also
shortens the window during prefill, which Triton gets right, so we built a custom mask that uses the
correct window for prompt positions and the shorter one for generated positions. Table~\ref{tab:confirm} shows the result. Triton matches the mixed reference at
exactly the noise level the correct backends reach against the correct window, and a control with
a window longer than the sequence makes all three backends agree.

\begin{table}[t]
\caption{Mean absolute log-probability difference against Transformers (FP32), random-weight
Gemma~3 with $\W = 16$, bfloat16, A100.}
\label{tab:confirm}
\small
\begin{tabular}{@{}lrrr@{}}
\toprule
Reference & Triton & FlashInfer & torch \\
\midrule
correct window $\W$                         & 0.0498 & 0.0036 & 0.0036 \\
prompt $\W$, generated $\W{-}1$             & \textbf{0.0037} & 0.0552 & 0.0557 \\
control, $\W = 4096$                        & 0.0035 & 0.0035 & 0.0035 \\
\midrule
correct window $\W$, with our fix           & \textbf{0.0035} & 0.0036 & 0.0036 \\
\bottomrule
\end{tabular}
\end{table}

\subsection{Why it survived}
The defect was not unknown. Two earlier pull requests addressed it. One was closed automatically
as a stale draft; the other was closed after reviewers measured a 1.2--1.9\% slowdown in local
decoding. Our measurements explain why that trade-off looked reasonable. On Gemma~3 1B, whose window
is 512, the Triton and FlashInfer backends produce identical greedy outputs and identical error
against the reference. The missing key is always the oldest one in the window, and attention to
distant keys is small: the measured attention weight in a trained model decays roughly as a power
of distance~\cite{swfa2026}, so the weight at distance 512 is about 25 times smaller than at distance
16. Scaled accordingly, the gap we see at $\W = 16$ shrinks to about 0.002 at $\W = 512$, an order
of magnitude below the bfloat16 noise of 0.012. An accuracy benchmark would not have caught it.

The picture changes for smaller windows. gpt-oss-20b uses $\W = 128$, and on our hardware the Triton
backend is SGLang's only backend that supports its sinks. Before the fix, Triton's decoding is closer
to a reference with a one-key-shorter window (0.0279) than to the correct reference (0.0330); after
the fix the ordering reverses (0.0248 against 0.0225), and the error against the correct reference
drops by about 32\%. We used only four prompts and this setup is noisy, so we treat the magnitude as
indicative, but the reversal itself is consistent.

\subsection{Fix}
Our fix reads one more key on the decode paths only, where the sequence length already counts the
query, and enlarges the corresponding CUDA-graph buffer. A regression test built on the small
model fails on SGLang 1.0.1 and passes with the fix, and the Gemma~3 1B outputs are unchanged. The
fix is under review upstream as SGLang pull request \#61442.

\section{Discussion}

\paragraph{Test with small windows.}
The SGLang defect is invisible at $\W = 512$ and obvious at $\W = 16$. End-to-end accuracy tests on
production models are the wrong instrument for window semantics; differential tests on small
windows are cheap and decisive. The existing Triton sliding-window test in SGLang measures MMLU on a
model with $\W = 1024$, which is exactly the regime in which this defect cannot be seen.

\paragraph{One definition of a window.}
The convention class exists because the same number means different things in different
libraries. A single conversion helper, or a configuration field that states its convention
explicitly, would remove it. Model releases could help by stating in their documentation whether
the window counts the current token.

\paragraph{Reject loudly.}
Unsupported combinations that are silently accepted are silent 61\% of the time. A backend that
cannot honour a window or a sink should refuse to run rather than fall back to full attention.

\paragraph{Kernels are only part of the problem.}
Verified kernels matter, but in our data they account for less than a tenth of the defects. Most of
the rest is in code that decides which keys a kernel sees, and that code is rarely tested against a
reference at all.

\section{Threats to validity}

Labels were produced with LLM assistance. We mitigated this with a two-stage design, by reporting
agreement, and by validating against a hand-labelled sample, but a sample of 60 leaves wide
intervals on some estimates. Collection is title-based and misses an estimated 19\% of defects. An
issue and the pull request that fixes it can both appear in the dataset. The time distribution is
heavily weighted towards 2026, so trends reflect a period of rapid change. The audit is a static
reading of code at fixed commits, and our gpt-oss measurement uses a small sample.

\section{Related work}

Empirical studies of deep learning software have catalogued bugs in frameworks and
applications~\cite{islam2019dlbugs,humbatova2020taxonomy,jia2021dllibbugs}, and recent work has turned
to LLM inference engines in general~\cite{firstlook2026} and to diagnosing their silent
errors~\cite{ekka2026}. Our study is narrower. Because it follows one feature across seven stacks, it
can explain a pattern that broader studies do not isolate. On the kernel side,
FlashAttention~\cite{dao2022flashattention,dao2023flashattention2,shah2024flashattention3},
FlexAttention~\cite{dong2024flex}, FlashMask~\cite{wang2025flashmask} and SWFA~\cite{swfa2026}
provide efficient masked attention; our results suggest that the hard part of sliding-window
support lies elsewhere. Hybrid key--value cache management for local and global layers is treated
in engine documentation~\cite{vllmhybrid} and in serving systems~\cite{kwon2023vllm,zheng2024sglang}.

\section{Conclusion}

Most of the sliding-window defects we found are not in attention kernels. Across seven inference
stacks we identified 636 verified defects, most of them in cache management and glue code, and 39\%
of them silent. The silent ones cluster in semantic classes that crash-oriented
testing does not reach, and at least one of them persisted precisely because it was too small to
see on the models people test with. Differential testing on deliberately small windows finds such
defects quickly. We will release the dataset, codebook, audit notes and harness to make that easy.

\begin{acks}
Large language model tools assisted with the first labelling pass and the strict verification stage
(Section~\ref{sec:method}), with writing analysis and testing code, and with editing this manuscript.
The author designed the study, validated the labels against a hand-labelled sample, ran and checked
every experiment, reviewed all text, and takes full responsibility for the content of this paper.
\end{acks}

\bibliographystyle{ACM-Reference-Format}
\bibliography{refs}

\end{document}